%% file: main.tex
\documentclass[10pt]{article}
\usepackage[preprint]{tmlr}
\usepackage{hyperref}
\usepackage{url}

\usepackage{textcomp}
\usepackage{booktabs}
\usepackage{placeins}
\usepackage{flafter}
\usepackage{graphicx}
\usepackage{array}
\usepackage{calc}
\input{glyphtounicode}
\pdfglyphtounicode{endash}{2013}
\pdfglyphtounicode{emdash}{2014}
\usepackage{natbib}
\usepackage{amsmath,amssymb}
\input{math_commands.tex}

\newsavebox{\tmlrtabbox}

\providecommand{\tightlist}{%
  \setlength{\itemsep}{0pt}\setlength{\parskip}{0pt}}

\title{\texorpdfstring{\raggedright Communication-Mode Selection in Multi-Agent LLMs\\
under Distributed Information}{Communication-Mode Selection in
Multi-Agent LLMs under Distributed Information}}

\author{Yisen Xi\\
\texttt{xys21@tsinghua.org.cn}}

\def\month{MM}
\def\year{YYYY}
\def\openreview{\url{https://openreview.net/forum?id=XXXX}}

\begin{document}
\maketitle

\begin{abstract}
Published studies reach different conclusions about whether LLM agents should discuss
or vote. We show that the answer depends on the task's information
structure. Holding the protocol set, models and information budget
fixed, we compare five communication modes on two tasks: an official
65-task hidden-profile benchmark, where the deciding facts are split
across agents and no agent can solve a task alone, and a distributed
allocation domain with a deterministic integer-linear-program (ILP)
optimum, where each agent can form a useful judgment alone. Voting's
value inverts between the two. Under hidden profiles, group chat
reaches 0.92 group-correct accuracy (glm-5.2), while voting collapses
to 0.015--0.031, below the agents' own individual accuracy (0.11--0.15).
Under allocation, voting remains cost-effective, reaching 49--54\% of
the ILP optimum at about a quarter of group chat's token cost. To
compare the group-chat advantage over voting across the two domains,
we use paired Cohen's $d$, a scale-free effect size. For glm-5.2, it
falls from $2.70$ to $0.45$ as complementarity weakens; qwen3.8-flash
shows a similar compression, while deepseek-flash (v4.1) is nearly
unchanged.
Before choosing between discussion and voting, measure whether agents can judge alone.
\end{abstract}

\section{Introduction}\label{introduction}

Multi-agent LLM systems have to pick a communication pattern (open
discussion, silent voting, a manager, a pipeline, or structured debate),
and the published measurements of which pattern helps are mixed.
Under full-information reasoning, communication can be a net tax
(``Interaction Tax'') and majority voting already captures most of the
gain from debate (``Debate or Vote''); under hidden-profile decisions,
discussion improves over independent answers but still lags
full-information single agents (HiddenBench). Each
study anchors its protocol comparison to one task structure, so the
same mode set is never ranked on both kinds of task.

We argue that the value of a mode depends on how decision-critical
information is distributed. When individual judgments are already
informative (weak complementarity), voting is viable; when unique facts
must be pooled (strong complementarity), discussion is required and
voting collapses below chance. To test that, we run five modes (group
chat, independent voting, pipeline, manager-mediated delegation,
and debate) under a shared two-round budget on two endpoints: Task
Allocation (30 weakly complementary games with an ILP optimum) and the
official 65-task HiddenBench. Three flash-class models
(deepseek-flash, glm-5.2, qwen3.8-flash) give 1,425+ task--mode--model primary cells, plus
temperature, round, and sampling checks.

\textbf{Contributions.}

\begin{enumerate}
\def\labelenumi{\arabic{enumi}.}
\item
  \textbf{Task information structure as a moderator of
  communication-mode value.} We hold the protocol set, the models and
  the information budget fixed and vary the task structure across its
  two endpoints. Voting goes from last-ranked to viable: under strong
  complementarity group chat dominates and voting collapses, while
  under weak complementarity voting remains viable (\S{}4). We report
  orderings only where the paired tests separate.
  A fourth flash-class model from a fourth vendor (collection windows in
  \S{}A) reproduces the inversion in both domains (Appendix~C).
\item
  \textbf{The discussion advantage compresses with complementarity.}
  The group-chat advantage over voting, measured by the scale-free paired Cohen's $d$, falls from
  2.70 to 0.45 for glm-5.2 ($6.0\times$) and from 0.61 to 0.06 for
  qwen3.8-flash ($10.2\times$) between HiddenBench and Task Allocation
  (Appendix Table~\ref{tab:d_cross}), whereas deepseek-flash is nearly unchanged
  ($1.41$ vs $1.32$).
\item
  \textbf{An endpoint design for the moderator, calibrated against a
  reference implementation.} Five modes run at both ends of the
  complementarity axis. The adapter agrees with the reference
  implementation's opus-4.5 report on 60 of its 63 per-task outcomes
  (Appendix Table~\ref{tab:calib}), and the design is released as the
  instrument for the findings above.
\end{enumerate}

The remainder is organized as follows. \S{}2 situates the work against
single-structure studies. \S{}3 presents the information-structure
moderator, the hypotheses and the shared protocol. \S{}4 reports
the vote inversion at both complementarity endpoints, then the
dose-response and model-moderation checks. \S{}5 discusses implications
and limitations. \S{}6 concludes.

\section{Related Work}\label{related-work}

\paragraph{Empirical studies of multi-agent LLM communication.}

The recent literature measures \emph{whether} communication helps LLM
groups. HiddenBench \citep{li2025hiddenbench} introduces a 65-task
hidden-profile benchmark and documents systematic collective-reasoning
failures under distributed information; on the same benchmark, a public
reference implementation reports large discussion gains for opus-4.5
(pre-discussion 0.13 $\rightarrow$ post-discussion 0.89) \citep{metavert2026hiddenbench}. ``Debate or Vote'' \citep{choi2025debate}
decomposes multi-agent debate gains on reasoning benchmarks and finds
majority voting accounts for most of the improvement. Two recent studies
take up related questions on different axes: \citet{tan2026investigating}
probe how far free-form debate scales as an oversight strategy, and
\citet{jain2026collaborative} vary network structure and data heterogeneity
across a network of interacting LLMs. \citet{xie2026communication} ask when a
short message helps a sender--executor pair, varying message content and
receiver capacity instead of the communication mode. None contrasts
a fixed protocol set across two information structures. \citet{toxtli2026hidden} come closest in
design, crossing synchronous with asynchronous discussion and shared with
hidden information in three-agent groups. Their two modes are both
discussion channels, and voting appears only as the post-discussion
decision rule, so there is no independent voting arm to compare; the
study also stays in a single domain. \citet{mansuri2026dissent} model when
discussion overturns an incorrect majority on HiddenBench and identify
withheld dissent as a central bottleneck. \citet{li2026infodelphi} supply
single-domain evidence for the axis itself: removing designed information
asymmetry eliminates most deliberation gains in forecasting.
\citet{park2026teamgym} independently show that which speaker-selection
structure works best depends on how pivotal facts are distributed across
agents, and \citet{imel2026memory} find that memory and compression
policies flip with fact ownership; neither evaluates an independent
majority-vote arm comparable to our voting condition.

Our work differs on the independent variable: HiddenBench and Debate or Vote each compare
interaction protocols within a single task-information regime
(hidden profiles / full-information reasoning), while we vary the \emph{task information structure itself} (weakly
complementary allocation vs.~hidden-profile decisions) and show that the
protocol ranking changes with it (most sharply, whether voting works at
all). The vote inversion we report (\S{}4.2) qualifies Choi et al.'s
single-structure conclusion: their full-information tasks (a regime our
design does not cover directly) sit at the opposite end of the same
axis, and their voting-favouring result is consistent with a setting in
which individual judgments remain informative on their own.

\paragraph{Interaction tax and communication convergence.}

``Interaction Tax'' \citep{ann2026interaction} shows that under \emph{full
information}, LLM agent communication can become a net tax on solution
quality, particularly when interacting agents run diverse models;
same-model teams can still gain. This is
the boundary case of our theory: with zero information asymmetry there
is nothing to pool, so discussion adds conformity without information.
Our weakly-complementary and hidden-profile results fill the region
between full information and strong complementarity that the tax result
leaves open. Taken together, the two bodies of evidence bracket communication
value as a function of task information structure (tax at zero
asymmetry, neutral-to-mild benefit at weak asymmetry, strong benefit
under hidden profiles). Related work on representational collapse \citep{patel2026collapse} documents that independently generated rationales from role-conditioned agents are near-duplicates in embedding space. Our embedding-independent design (decision accuracy over
representational distance) keeps the measurement distinct.

\paragraph{Harness and platform layer.}

A survey of LLM multi-agent systems \citep{guo2024survey} catalogs
collaboration mechanisms but treats communication architecture as an
engineering choice. Public harnesses ship coordination as built-in
primitives: AutoGen's group chat \citep{wu2024autogen}, Hive's
queen--worker loop \citep{hive2026}, OpenHarness's swarm
\citep{openharness2026} and DeepSeek Harness's plugin orchestration
\citep{deepseek2026harness}. Topology-search methods vary the
communication graph \citep{liu2024dylan,zhang2025cut,zhang2025gdesigner}
or route messages round-by-round on signals that include information
complementarity \citep{tambwekar2026proxifield},
a different axis from the five-mode contrast we cross with task
information structure. The protocol in \S{}3.3 is the instrument for that
contrast.

\paragraph{Task-dependent protocol selection.}

A parallel line makes protocol choice itself a learned per-task decision:
DATS selects among five code-generation topologies by predicted success
minus cost \citep{hong2026dats}, IMACS routes among six collaboration
algorithms with a contextual bandit \citep{chen2026imacs}, and
\citet{kwak2026leadership} finds that no coordination controller dominates
by accuracy across four task regimes. All three establish that protocol value is
task-dependent. None identifies the task's \emph{information structure} as
the moderating variable, which is the axis we manipulate directly.

\paragraph{Theory foundations.}

We import three results from outside the LLM literature: the
hidden-profile paradigm \citep{stasser1985pooling,schulz2012synergy} as the canonical
strong-complementarity task family; media richness theory \citep{daft1986organizational} as the mapping from task equivocality to communication
richness; and Condorcet's jury theorem \citep{condorcet1785essai,grofman1988rousseau} as the formal account of when
aggregation without communication is sound. The closest designs vary
information distribution within a single discussion format
\citep{toxtli2026hidden}, within a single deliberation framework
\citep{li2026infodelphi}, or across speaker-selection structures
\citep{park2026teamgym}. We are not aware of prior work that crosses
aggregation mechanisms, including no-exchange voting, with the task's
information structure under a fixed information budget.
Table~\ref{tab:position} places this paper against single-structure studies.
\input{tab_position}
\FloatBarrier

\section{Method}\label{method}

\subsection{Task information structure as the moderator of communication value}\label{task-information-structure-as-the-moderator-of-communication-value}

We start from a distinction that the multi-agent-LLM communication
literature has not treated as an independent variable: the
\emph{information structure of the task}, specifically the degree to
which decision-relevant information is distributed complementarily
across agents.

\begin{itemize}
\tightlist
\item
  \textbf{Weak complementarity.} Each agent's private information is
  largely redundant with others'. Individual judgments formed from
  private information are informative on their own. Majority aggregation
  of independent judgments is then theoretically sound: Condorcet's jury
  theorem \citep{condorcet1785essai} states that for voters whose individual accuracy exceeds
  chance, majority accuracy approaches certainty as group size grows.
\item
  \textbf{Strong complementarity (hidden profile).} Decision-critical
  facts are unique to single agents \citep{stasser1985pooling}: no agent
  can reach the correct decision alone, and correct group decisions
  require \emph{pooling} unshared information. Majority voting now has
  nothing to aggregate: the Condorcet precondition (informative
  individual judgments) is violated by construction \citep{grofman1988rousseau,ladha1992condorcet}.
\end{itemize}

Media-richness theory \citep{daft1986organizational} supplies the
communication-side prediction: richer media (free-form, synchronous,
multi-directional exchange) are required as task equivocality
(ambiguity about which interpretation and decision are appropriate) rises.
Group chat is the richest mode in our protocol (all-to-all, unrestricted
turns); voting is the leanest (no exchange). Mapping information
structure onto richness, richer modes should matter precisely when
complementarity is strong.

\textbf{Task-level predictions.} (1) Under strong complementarity, the
mode ranking should be steep: group chat far ahead, voting near
chance. (2) Under weak complementarity, the ranking should flatten:
group chat still ahead but voting viable. (3) Along the asymmetry axis between these
endpoints, the \emph{value of discussion} (group chat minus voting) is predicted to increase with asymmetry. Monotone scaling is the strong form of that prediction and is tested as such (\S{}4.3).

\subsection{Hypotheses}\label{hypotheses}

We treat communication mode as the manipulated variable and hold
constant (within each task structure) the agent pool, the per-agent
information set, the exchange budget (fixed two rounds; \S{}3.3), and
temperature. Group decision quality is measured as post-communication
group correctness (HiddenBench: strict majority of the four agents correct (an all-agents-correct variant is reported alongside); Task Allocation:
normalized reward vs.~ILP optimum). Because metrics are domain-specific,
cross-structure claims are made on mode \emph{rankings} and on the
\emph{difference} group chat $-$ voting, never on raw levels. The two
endpoints also differ in modality (numeric allocation vs.\ narrative
choice), scoring, agent count and the presence of a manager, so the
ranking inversion is an empirical contrast along the complementarity
axis. \S{}\ref{limitations} discusses the
confounds that keep it from a clean manipulation of information structure.

\textbf{H1 (dominance under strong complementarity).} In hidden-profile
tasks (HiddenBench), group chat yields significantly higher
post-communication group correctness than every other mode, including
voting, which falls below chance.

\textbf{H2 (viability of voting under weak complementarity).} In weakly complementary tasks (Task Allocation), group chat remains best and voting remains viable, although the size of the group-chat advantage is model-dependent (modest for glm-5.2, large for deepseek-flash (v4.1), unresolved for qwen3.8-flash; \S{}4.2). Under strong complementarity, voting collapses. We test H2 on the collapse, which every model arm reproduces, and report the weak-complementarity half as model-dependent (\S{}4.2, Appendix Table~\ref{tab:ta_tests}).

\textbf{H3 (dose-response within domains, exploratory).} Within each structure, the
discussion advantage (group chat $-$ voting) increases with that
structure's own measure of information asymmetry: across Task Allocation
games (split by private-information share) and across HiddenBench tasks
(by hidden-fact count). We do not place the two structures on a shared
numeric asymmetry scale. The cross-structure claim is the ranking
inversion of H2.

\textbf{H4 (model moderation, exploratory).} Model identity moderates
mode effects, and the best model under discussion may invert across task
structures (numeric planning vs.~conversational integration capability
profiles). We treat H4 as exploratory: three models cannot support strong
claims (\S{}5.2).

H1 alone could be met by a single hidden-profile domain but would then
replicate the official benchmark's own finding. H2 is the theory's distinctive prediction and
requires the low-complementarity endpoint as a contrast: without Task
Allocation there is no inversion. Conversely, a single
weakly-complementary domain would show only a modest group-chat
advantage not resolvable from task-specific noise. H3 is a
within-domain check on the same mechanism (using each structure's own
asymmetry measure, so that it is not exposed to the cross-domain
confound) and its strong (monotone) form is not uniformly supported
(\S{}4.3). The empirical
design therefore instantiates the theory's independent variable at two
levels instead of accumulating replications within one level.

\subsection{Protocol}\label{protocol}

Our central methodological contribution is a \emph{protocol layer} that
instantiates five communication modes over any distributed-information
task and measures their decision quality under identical information
budgets. Both task domains (Task Allocation, \S{}4.2; HiddenBench, \S{}4.1) are
instances of this protocol. The protocol itself is domain-agnostic and
released open-source.

\emph{Attribution.} The protocol layer, the measurement battery and the
HiddenBench adapter are our own work. The Task Allocation task domain
(game generator, deterministic ILP ground truth and the normalized-reward (NR) and valid-ratio (VR) metrics)
is adapted from the open-source \emph{Deliberative Collaboration}
framework \citep{wang2026deliberative}. Our adaptations to it are the
multi-model LLM layer, the disclosure-instruction prompt revision and
parser robustness, and every Task Allocation cell in this paper runs
through those adapted layers. HiddenBench is the official benchmark \citep{li2025hiddenbench}, used unmodified apart from our mode adapter.

\paragraph{Communication modes.}\label{communication-modes}

Each mode defines (i) the \emph{information-exchange topology} among
agents, (ii) the \emph{content unit} exchanged, and (iii) the
\emph{decision rule} that converts the exchange into a final group
answer (\mbox{Table~\ref{tab:modes}}). All modes share the same agents (identical system prompts per
task), the same per-agent information set, and the same two-round
exchange budget.

\begin{table}[t]
\caption{The five communication modes.}
\label{tab:modes}
\begin{center}
\small
\setlength{\tabcolsep}{0.2cm}
\begin{tabular*}{\linewidth}{@{\hspace{0.1cm}\extracolsep{\fill}}
  >{\raggedright\arraybackslash}p{0.12\linewidth}
  >{\raggedright\arraybackslash}p{0.19\linewidth}
  >{\raggedright\arraybackslash}p{0.24\linewidth}
  >{\raggedright\arraybackslash}p{0.35\linewidth}
  @{\hspace{0.1cm}}}
\toprule
\textbf{Mode} & \textbf{Topology} & \textbf{Exchanged unit} & \textbf{Final decision} \\
\midrule
Group chat & all-to-all, 2 rounds & free-form turns & each agent after all turns \\
Vote & no exchange & --- & majority of pre-communication answers \\
Pipeline & chain: $i\rightarrow i{+}1$ & running summary & last agent's answer \\
Manager DM & hub-and-spoke & answer + key private fact & manager's answer \\
Debate & propose~$\rightarrow$~critique & proposals + critiques & each agent answers \\
\bottomrule
\end{tabular*}
\end{center}
\end{table}

\textbf{Disclosure instruction.} For narrative tasks a content-directed
prompt (``state the facts others most likely lack, in your own
words'') raises group-chat accuracy. It amplifies without being necessary:
without it, group chat still beats voting (Appendix C). The wording is
content-directed to avoid hallucinated fact
citations.

\paragraph{Measurement battery.}\label{measurement-battery}

For each task $\times$ mode $\times$ model cell we record: (i) individual
pre-communication accuracy; (ii) post-communication accuracy, averaged over agents; (iii) group correctness (strict majority of agents correct); (iv) communication
gain (post $-$ pre); (v) communication cost (exchanged tokens); and for
Task Allocation additionally normalized reward vs.~deterministic ILP
optimum and constraint feasibility. All cells run at temperature 0.5
with model thinking disabled. Both settings were verified empirically. \emph{Temperature.} A dispersion probe (n = 20 samples per
level on a six-option choice task) checks that the parameter is honored
instead of silently ignored. Output entropy increases with temperature
for all three models (values at T = 0/0.5/1.0:
deepseek-flash (v4.1) 0.00/0.61/1.16; glm-5.2 0.88/1.46/2.23; qwen3.8-flash 0.29/0.72/0.97). \emph{Reasoning.} All three APIs
were checked to run without reasoning tokens under our configuration.
\emph{Feasibility.} Ungated low-asymmetry cells are constraint-infeasible in
5.3\% of the main batch (24/450 across modes, 10/90 within group chat),
and materially more often under high asymmetry (the motivation for the deterministic feasibility-gated variant; \S{}4.2).

\textbf{Fixed budget, no early stopping.} All modes receive exactly two
exchange rounds with no consensus-based early termination. This is a
deliberate internal-validity choice: early stopping is only defined for
group chat (the other four modes have no ``consensus'' concept), and
allowing it would give group chat an asymmetric information budget,
confounding mode comparisons. Two rounds are also close to the reference
implementation's median consensus round (2.5 of a 15-round cap, measured on
the same benchmark) and are sufficient for the primary model (identical
outcomes at 2 vs 3 rounds; Appendix C).

\paragraph{Protocol fidelity.}\label{protocol-fidelity}

We validate the implementation two ways. First, a \emph{mode-fidelity
audit} maps each mode's topological specification onto its code and
fixes content-unit defects found in pilots (e.g., workers under manager DM
initially reported option labels only, starving the manager of private
facts; pipeline first hops did the same). Second, as the decisive
check, we \emph{calibrate the group-chat arm against the reference
implementation's HiddenBench report} on the official benchmark's own data and task
semantics. Per-task agreement is reported in \S{}4.1 and Appendix Table~\ref{tab:calib}. Agreement with an external reference at this
level bounds the risk of implementation-specific artifacts.

\paragraph{Reproducibility.}\label{reproducibility}

All modes and models read the same released \textbf{frozen task
instances}, whose per-agent information partitioning is fixed, so every
arm faces identical information sets and the comparisons are paired.
The generator itself is not re-playable, since the public-resource
split uses an unseeded random number generator in the task generator. The batch runner
supports checkpointed resumption.
HiddenBench main-batch rows store parsed choices, with raw text from a later capture run.
Data archive, task instantiation code, and protocol layer are released for reproduction.

\section{Experiments}\label{experiments}

The two endpoints disagree on whether voting is usable.
HiddenBench is in \S{}4.1 and Task Allocation in \S{}4.2. Voting is
last under hidden profiles (group-correct 0.015--0.031) and remains
usable on the allocation games (NR 49--54; second for glm-5.2 and
qwen3.8-flash, fourth for deepseek-flash). Cohen's $d$ for the group-chat
advantage over voting, and the within-domain checks, are in \S{}4.2--\S{}4.3
and Appendix Tables~\ref{tab:d_cross}, \ref{tab:ia_axis}, \ref{tab:hbdose}
and~\ref{tab:null}.

\subsection{HiddenBench}\label{hiddenbench}

\paragraph{Benchmark semantics.}\label{benchmark-semantics}

HiddenBench \citep{li2025hiddenbench} is an official open benchmark of 65
hidden-profile decision tasks drawn from diverse domains (evacuation,
site selection, logistics, reasoning, organizational choice). Each task
gives \emph{shared information} (visible to all agents) plus
\emph{hidden information} (unique facts, shuffled and partitioned so each
agent holds a disjoint subset). The hidden-profile constraint guarantees
that no agent can identify the correct option alone: the group-correct
decision requires pooling unique facts. We follow the official protocol:
agents first answer independently (pre), then communicate, then answer
again (post). Accuracy is scored against official ground truth. A public reference implementation report (opus-4.5; \citealt{metavert2026hiddenbench}) anchors comparability (\S{}3.3).

\paragraph{Design.}\label{design-for-this-paper}

\begin{itemize}
\tightlist
\item
  Tasks: 65 (all official); 4 agents per task (official default).
\item
  Factors: mode (5) $\times$ model (3: deepseek-flash (v4.1), glm-5.2,
  qwen3.8-flash): 65 $\times$ 5 $\times$ 3 = 975 main cells,
  temperature 0.5, two-round budget (\S{}3.3).
\item
  Information partitioning is fixed across modes and models (\S{}3.3).
\item
  Metric: post-communication group correctness (strict majority of the 4 agents correct; an all-agents-correct variant is reported alongside) as the primary decision-quality measure; per-agent post accuracy as secondary.
\item
  Reference models are three same-tier (flash-class) models across three
  vendors (the study's deployment context), all run with reasoning
  disabled; glm-5.2 serves as the primary evidence model (highest
  HiddenBench group-correct; \S{}4). A fourth arm (hy3, Tencent Hunyuan)
  is used only for the Appendix~B mechanism test and the Appendix~C
  replication, and is not part of the main panel.
\item
  Task difficulty is heterogeneous by construction: in the reference
  implementation report (which covers 63 tasks), 55 are solved exactly (post
  accuracy 1.0), 6 fail entirely and 2 partially: this spread
  supports the difficulty-boundary analysis (\S{}4.3).
\item
  The reference implementation ran at temperature 0.7 with a 15-round cap and
  the same 4 agents; our main batch uses temperature 0.5 with a fixed
  two-round budget (\S{}3.3). The calibration reported in \S{}4.1 therefore
  doubles as a cross-temperature robustness check.
\item
  Additional temperature-, round- and dual-sampling arms are reported in
  Appendix~C.
\end{itemize}

\paragraph{Results.}\label{hiddenbench-results}

\emph{Main effect.} Across all three models, group chat yields the
highest group-correct accuracy after communication (deepseek-flash (v4.1): 0.75; glm: \textbf{0.92};
qwen: 0.42; Table~\ref{tab:hb_main} and Figure~\ref{fig:f1}), exceeding the next-best mode by a wide margin
(glm: $+0.27$ over pipeline; deepseek-flash (v4.1): $+0.32$ over manager DM/debate). Voting (pure
aggregation of pre-communication judgments with no information
exchange) collapses: group-correct rates of 0.015--0.031 across models,
below the strict-majority chance level of these three- and four-option tasks (0.05--0.11).
The reference report's majority rule also fails on these tasks, but through
groups reaching no consensus. Our vote arm always emits an aggregate
answer, so the collapse measured here is a property of the aggregation
mechanism itself. A
Friedman test on per-task post-accuracy confirms a significant mode
effect for every model (glm: $\chi^2$=107.98, p=2.0e-22; deepseek-flash (v4.1): $\chi^2$=65.69,
$p<10^{-12}$; qwen: $\chi^2$=18.10, p=1.2e-03). Paired Wilcoxon tests show
group chat significantly outperforms voting for all models (glm:
p=2.85e-12, Cohen's $d$=2.70; deepseek-flash (v4.1): p=9.33e-10, $d$=1.41; qwen: p=1.6e-05,
$d$=0.61). After Holm correction within the four-contrast family, group
chat outperforms all remaining modes for glm-5.2 and for deepseek-flash (v4.1); for qwen3.8-flash only the contrast against voting survives
correction (Appendix Table~\ref{tab:t2}), so the sharper form of H1 holds for two of three
models. Bootstrap 95\% intervals for the headline cells are in Appendix Table~\ref{tab:hb_ci}. For glm (the primary model), the mode spectrum is sharply
two-tiered: group chat $\gg$ \{pipeline, manager DM, debate\} $\gg$ voting, with no
significant differences within the middle tier (p=0.20--0.59).

\input{tab_hb_main}

Paired tests are two-sided, and we report raw and Holm-adjusted p-values together, following the correction policy stated in \S{}A (Appendix Table~\ref{tab:t2}).

\emph{Calibration against the reference implementation.} The public reference implementation report \citep{metavert2026hiddenbench} (opus-4.5, same benchmark, free-form discussion protocol) achieves pre$\rightarrow$post accuracy 0.13$\rightarrow$0.89 (gain 0.76); our glm group-chat arm achieves 0.18$\rightarrow$0.93 (gain 0.75; Table~\ref{tab:hb_main}) and agrees with its per-task outcomes on 60/63 tasks (95.2\%), including the same six hard-task failures (Appendix Table~\ref{tab:calib}). This is a same-instrument check and does not claim protocol-equivalent replication.

\emph{Why voting falls below a single agent.} Individual no-exchange answers in the voting arm
under hidden profiles are correct at rates of 0.108--0.146, below the
0.25--0.33 chance level implied by three- and four-option tasks. When
individual accuracy falls below one half the Condorcet argument does not
merely lose force: with independent votes the majority is less accurate
than a single voter and approaches zero as the electorate grows
\citep{condorcet1785essai,grofman1988rousseau,list2001epistemic}, and
inter-voter correlation can further weaken the aggregation guarantee,
with effects that depend on voter competence and the correlation
structure \citep{ladha1992condorcet}. Our data match that signed
prediction: independent voting reaches group-correct 0.015--0.031, below
the individual no-exchange accuracy of 0.108--0.146. That individual accuracy
sits below random guessing is itself informative: the shared information
points to a shared-but-wrong option, so the deviation from chance reflects
a systematic bias, echoing the common-information bias documented in human
hidden-profile groups
\citep{stasser1985pooling,wittenbaum1999mutual}. A transcript-level check
supports the pooling mechanism: hidden facts surface in
discussion more often on solved than on failed tasks in all three models,
significantly when pooled (Mann--Whitney $p=2.4\mathrm{e}{-5}$) and
individually for qwen3.8-flash ($p=0.027$; the other two arms are
directional only, with too few failures or successes to resolve;
Appendix~C, Table~\ref{tab:share}).

\FloatBarrier

\subsection{Task Allocation}\label{task-allocation}

\paragraph{Instance semantics.}\label{instance-semantics}

Task Allocation is a synthetic distributed-allocation domain
\textbf{adapted from} the open-source \emph{Deliberative Collaboration}
framework \citep{wang2026deliberative}. The framework's repository ships 100 games. The
primary mode comparison uses 30 of the 67 low-asymmetry games. The 33
further high-asymmetry games supply the feasibility and gate analyses,
so 63 games in total are exercised. The 30 are taken in ascending
instance id from the low band, a rule fixed before any results were
inspected and independent of game difficulty, worker structure or
outcome. Each exercised game contributes its deterministic ILP ground
truth, and we adapt the agent / prompt / model layers to our
multi-model, multi-mode setting (adaptations in \S{}3.3). Our own
contribution is the five-mode communication layer and the measurement
battery. In each game, three agents (one leader and two workers) must
allocate 10 tasks under resource constraints; the scenarios span
cafeteria operations, research projects and camping. Each agent privately
observes its own private resources plus a partition of public resources. The manager must produce a
feasible allocation maximizing total value. Ground truth is computed
deterministically by integer linear programming (ILP) over the full
state. Normalized reward (NR) $= 100\times$ achieved reward / ILP optimum.
Feasibility, the valid ratio (VR), is enforced by deterministic constraint checking.

\paragraph{Design.}\label{design-parity}

Unlike hidden profiles, Task Allocation agents hold \emph{weakly
complementary} information: each worker can independently propose a
reasonable partial plan from its own resources, so the marginal value of
pooling is smaller and individual judgments are informative on their
own. We operationalize the degree of asymmetry as \textbf{IA = private
resource value / total resource value} (our own measure; the framework
ships no asymmetry label). Across the 100 games shipped with the
framework, IA falls into two clearly separated bands: a low band
(0.09--0.22; n = 67) and a high band (0.74--0.89; n = 33), with no games
in between. We evaluate a fixed subset of 30 of the 67 low-band games, together with all 33 high-band games, giving a
two-level manipulation of asymmetry within a single domain, measure and
ground-truth regime. Hidden-profile tasks, by contrast, withhold decision-critical facts from every agent by construction: a qualitative jump in asymmetry beyond any point on that numeric scale.

Same five modes, same three models, same temperature and budget policy
(manager may finalize after any round; main results use no deterministic
repair). 30 low-asymmetry games $\times$ 5 modes $\times$ 3 models = 450 main cells
(the 33 high-asymmetry games are used for the feasibility/gated
analyses) + 140 temperature + 90 gated cells. NR as primary metric (continuous reward quality); group correctness unavailable (no single ground-truth option).
Gated variant (deterministic feasibility repair) serves the deployment-
insurance analysis. It is an extension of the protocol outside the main
contrast.

\paragraph{Results.}\label{task-allocation-results}

Group chat remains best in every arm (NR: deepseek-flash (v4.1) 90.2; glm 69.7; qwen
55.7; Table~\ref{tab:ta_main}) but the size of its advantage is
model-dependent: the gap to the second-ranked mode is 1.9 NR points for
qwen3.8-flash (voting effectively tied with group chat), 16.6 for glm-5.2
and 36.1 for deepseek-flash (v4.1).
\textbf{Voting remains viable on cost-efficiency grounds}: NR
49--54 across models (deepseek-flash 49.2, glm 53.1, qwen 53.8) at about a quarter of the group-chat token
cost and three times its NR per token (Appendix Table~\ref{tab:cost}). In our 30-game sample it is second-ranked for glm and
qwen and fourth for deepseek-flash (v4.1). Statistical resolution differs by model. For deepseek-flash (v4.1), all four contrasts against group chat survive family-wise Holm correction. For qwen3.8-flash, three of four survive; the group-chat advantage over voting is unresolved ($\Delta$ = $+1.9$ NR, 95\% CI $[-9.4, +13.1]$). For glm-5.2, the contrasts are directionally consistent but none survives correction ($\Delta$ = $+16.6$ NR, raw p = 0.018, Holm p = 0.072; Appendix Table~\ref{tab:ta_tests}). Voting's rank
\textbf{inverts under hidden profiles}: it is last there
(group-correct 0.015--0.031). Figure~\ref{fig:f2} plots that
contrast. The mechanism is the Condorcet condition in \S{}4.1 and \S{}3.1:
aggregation works when individual judgments are independently informative.

\textbf{Paired effect sizes.} Across domains the group-chat advantage over voting is measurable in Cohen's $d$, which is scale-free: $d$ = 1.41 (HiddenBench) vs 1.32 (Task Allocation) for deepseek-flash (v4.1), 2.70 vs 0.45 for glm-5.2, and 0.61 vs 0.06 for qwen3.8-flash (Appendix Table~\ref{tab:d_cross}). The ordering flattens as the domain moves towards weak complementarity, with glm-5.2 and qwen3.8-flash showing $6.0\times$ and $10.2\times$ reductions. glm-5.2's unresolved contrasts are small effects consistent with the flattening H2 predicts, not evidence of no difference.

\input{tab_ta_main}
\input{fig_results}

\subsection{Dose-response and model moderation}\label{dose-response}

\emph{Within-domain dose-response (Task Allocation).} The two asymmetry bands share task family, metric, generator and ILP target (30 low-asymmetry games, median IA 0.146; 33 high-asymmetry games, median IA 0.798). The group-chat advantage over voting grows with asymmetry for deepseek-flash (v4.1; $+41.0$ $\rightarrow$ $+52.8$ NR, one-sided Mann--Whitney p=0.043) and directionally for glm-5.2 ($+16.6$ $\rightarrow$ $+26.1$, p=0.33). For qwen3.8-flash it reverses ($+1.9$ $\rightarrow$ $-7.4$, p=0.95), and voting becomes the top-ranked mode (64.5). A finer 16/14 split inside the low band is noisy and sensitive to the September 2026 serving update (Table~\ref{tab:t4}). The relation is thus model- and arm-dependent. Because this contrast varies asymmetry within a single task family, it is not exposed to the cross-domain confound (Appendix Tables~\ref{tab:ia_axis}, \ref{tab:dose_ci} and~\ref{tab:t4}).

\emph{Within-domain dose-response (HiddenBench).} glm group-chat
accuracy is higher on tasks with four hidden facts (56/58 = 0.97) than
with three (4/7 = 0.57; Fisher exact p=0.007). The three-fact cell is
small (n=7), so we treat this as corroborating evidence only. The
direction holds for deepseek-flash (v4.1) (46/58 vs.\ 3/7, p=0.056) but
not for qwen3.8-flash (24/58 vs.\ 3/7, p=1.0; Table~\ref{tab:hbdose}).

\emph{Difficulty boundary.} The value of discussion decays with task
difficulty: splitting tasks by the reference implementation's outcome
(55 solved exactly vs.~8 failed or partial), glm's gain is $+0.83$ on
the solved group vs.~$+0.44$ on the failed/partial group (Mann--Whitney
p=0.026). Discussion cannot rescue tasks that are unsolvable even with
full information (6/65 tasks fail for the reference opus-4.5 run as well).

\paragraph{Model moderation.}\label{model-moderation}

The best model under group chat \emph{inverts across task structures}:
deepseek-flash (v4.1) dominates numeric allocation (TA: 90.2 vs glm 69.7) while
glm-5.2 dominates narrative hidden-profile reasoning (HB group-correct:
0.92 vs deepseek-flash 0.75; both paired tests $p<10^{-5}$). This is
consistent with an interaction between model capability profile (numeric
planning vs.~conversational integration) and task type. qwen3.8-flash underperforms
throughout (HiddenBench group-correct 0.42; Task Allocation 55.7), and shows near-zero discussion
benefit: its failure mode is individual reasoning (it misreads critical
facts) while the communication channel itself works (it \emph{does} benefit from
pipeline). Three models is too small a panel for strong claims; we
report this as exploratory (see \S{}5.2).

\FloatBarrier

\section{Discussion}\label{discussion}

\subsection{Implications for mode selection}\label{task-structure-mode-selection}

The cross-structure evidence supports three rules for
practitioners building agent-based decision workflows:

\begin{itemize}
\tightlist
\item
  \textbf{Strong complementarity (hidden-profile regime).} Use group
  chat (or an equally rich channel) with an explicit disclosure instruction. Voting fails here: it operates below chance because individual judgments are uninformative by construction. Budget at least the cost of pooled discussion; the quality gain we measure far exceeds the token cost of two rounds. Per-mode cost and quality figures are tabulated in Appendix Table~\ref{tab:cost}.
\item
  \textbf{Weak complementarity.} Voting is a usable low-cost default where individual judgments are informative (\S{}4.2), though the margin is model-dependent: group chat stays far ahead for deepseek-flash (90.2 vs.\ 49.2). Escalate to group chat only when the marginal accuracy gain justifies the communication cost (token ratio $4.3\times$, dollar cost $4.1\times$, wall-clock $4.0\times$). On the three-model mean, debate costs $2.5\times$ voting in tokens, $2.5\times$ in dollars and $2.6\times$ in wall-clock at a slightly lower NR (49.9 vs.\ 52.0, point estimate; the contrast is not tested pairwise and does not hold for every model; Appendix Table~\ref{tab:cost}).
\item
  \textbf{Boundary: very hard tasks.} Discussion does not rescue tasks
  that are unsolvable with full information (both our models and
  the reference opus-4.5 run fail the same 6/65 HiddenBench tasks; discussion gain
  decays with difficulty, p=0.026). Deployers should triage: measure
  full-information solvability first; do not spend discussion budget
  where pooling cannot help.
\end{itemize}

Recent results sit at different points on the same axis:
communication as tax under full information
(Interaction Tax), voting $\approx$ debate under full-information reasoning
(Debate or Vote), and discussion as necessity under hidden profiles
(HiddenBench). The vote
results make that concrete: the aggregation rule that is viable on
allocation tasks is below chance on hidden profiles.

Hidden-profile tasks were built to study human group decision-making. The canonical human finding is that discussion could in principle pool distributed information, but groups systematically underweight unshared information \citep{stasser1985pooling}. Our failure modes have direct agent analogues: without an explicit disclosure instruction, agents under-share unique facts, the same common-information bias documented in humans, and voting fails identically. The protocol layer can therefore serve as a behavioral testbed for human group-decision theories (future work), and designers of agent-based decision support can borrow from that literature.

\subsection{Limitations}\label{limitations}

\begin{enumerate}
\def\labelenumi{\arabic{enumi}.}
\tightlist
\item \textbf{Cross-domain confound.} As noted in \S{}3.2, Task Allocation and HiddenBench differ in more than information structure (numeric vs.\ narrative, three vs.\ four agents, continuous vs.\ discrete scoring, manager present or absent), so the inversion is not attributable to information structure alone. Within Task Allocation those factors are held fixed and the low/high-asymmetry contrast is reported (\S{}4.3); the relation is nevertheless reported as partial and model-dependent.
\item \textbf{Model panel.} Three flash-tier models of comparable class (one
  per vendor, all three vendors based in China); H4 (model moderation) is exploratory and the
  capability-profile interpretation is speculative without a broader and
  more diverse panel.
\item
  \textbf{No human subjects.} Agent-human comparisons in \S{}5.1 reference
  published human results indirectly. We ran no human experiments.
\item
  \textbf{Fixed two-round protocol} (no consensus early stopping) trades
  ecological fidelity for internal validity (\S{}3.3). Official-protocol
  agreement bounds the resulting bias.
\item
  \textbf{qwen3.8-flash} underperforms throughout. Its near-zero discussion
  benefit is more an individual-reasoning floor than a
  communication-mode effect.
\item
  \textbf{Temperature sensitivity} is tested on 15-task subsets (main
  model, all modes; others, polar modes), reported with sample sizes.
  Cells are single decoding runs. Dual-sampling was performed only on
  HiddenBench tasks 1--10 (Appendix~C), so within-cell sampling noise is
  bounded only there.
\item
  \textbf{Domain coverage.} Two task families (allocation,
  hidden-profile decisions); broader coverage along the asymmetry axis is
  future work (Appendix~C).
\item
  Cost accounting is token- and dollar-based (vendor list prices, snapshot 2026-09-16). Wall-clock is logged per cell but was not a planned latency study.
\end{enumerate}

\section{Conclusion}\label{conclusion}

Communication architecture is a decision variable in multi-agent LLM
systems, and which setting is right depends on the task's information
structure. With a shared five-mode protocol checked against an official
benchmark, voting's viability inverts: group chat has the highest point
estimate in both structures, while voting, viable under weak
complementarity (NR 49--54), collapses to 0.015--0.031 group-correct
under hidden profiles. The size of this gap varies by
model. For glm-5.2 and qwen3.8-flash, it is 6--10$\times$ smaller under weak
complementarity, while for deepseek-flash (v4.1) it barely changes. The
within-domain discussion effect follows
information asymmetry only in part and model-dependently. How much
decision-critical information is unique to one agent is the quantity to
measure before choosing a lean protocol. Protocol layer, data and task
instantiations are released for reproduction.

\section*{Broader Impact Statement}
This work matches a communication protocol to a task's information structure instead of using discussion or voting as a universal default. Misapplied in deployment, this choice can cause harm: when hidden-profile decisions (credit review, hiring, incident triage) are delegated to multi-agent systems, majority vote can yield below-chance group outcomes that still look procedurally legitimate, while over-generalising the weakly complementary result can suppress discussion where unique facts must be pooled. Both failures are quiet ones. The system returns an answer either way, and nothing in the output flags that the aggregation rule was wrong for the task.

\bibliographystyle{tmlr}
\bibliography{refs}

\appendix
\raggedbottom
\makeatletter
\setlength{\@fptop}{0pt}
\setlength{\@fpsep}{8pt}
\setlength{\@fpbot}{0pt plus 1fil}
\makeatother
\setlength{\floatsep}{8pt}
\setlength{\textfloatsep}{8pt}
\setlength{\intextsep}{8pt}

\section{Reproducibility and analysis conventions}\label{a.-reproducibility-and-analysis-conventions}

\textbf{Statistical conventions.} Within each model-domain family the
four contrasts against group chat form one family; pairwise reporting is
gated on the omnibus Friedman test and Holm is applied within the
family, with raw and corrected p-values reported together. A contrast
below the family threshold is described as not resolved by our sample,
never as evidence of no difference. Group accuracy uses the
strict-majority rule over the four agents. The omnibus test is
Friedman's test on per-task post-communication accuracy
(\texttt{scipy.stats.friedmanchisquare}, N = 65 tasks, k = 5 modes);
pairwise tests are two-sided Wilcoxon signed-rank
(\texttt{scipy.stats.wilcoxon}) with paired Cohen's $d$ =
mean(diff)/sd(diff); the HiddenBench dose test groups tasks by the
number of hidden facts (3 vs 4) and uses Fisher's exact test; the
Task-Allocation dose test in \S{}4.3 compares the 30 low-asymmetry games
with the 33 high-asymmetry games using a one-sided Mann--Whitney U test
(Appendix Table~\ref{tab:ia_axis}), with a 16/14 split of the low band
reported as a lower-resolution check (Appendix Table~\ref{tab:t4}). Mode means carry \textbf{percentile bootstrap 95\% intervals}
(10,000
resamples, fixed seed), reported for Task Allocation in Table~\ref{tab:ta_main}
and for the HiddenBench headline cells in Table~\ref{tab:hb_ci}.

\textbf{Pre-communication resampling.} Pre-communication rounds are
re-sampled independently for every cell, so a per-cell individual
accuracy carries decoding noise at the sampling temperature; the
per-task values take k/4 for k of the four agents, and the model-level
pre accuracies differ across modes by at most 0.03 (about one to two
standard errors of a 65-task mean). All reported gains use the cell's
own pre-communication round.

\textbf{Panel completeness.} All ratios are computed over successfully
completed cells; batch failures are not written as rows, and we verified
that execution records and result rows match with no gaps (all attempted rows present, none missing). Task Allocation result rows have no per-cell health or error column; runner-side faults are identified from logs. Across the full execution
archive, 21/6,116 cells (0.34\%) had intermediate proposals
degraded by infrastructure fallbacks. Excluding them changes no reported
conclusion except the deepseek-flash middle-rank detail noted in \S{}4.2 (all 70
mode-pair contrasts recomputed; 2 flips, both involving debate in one
arm).

\textbf{Version disclosure.} The model identifier
\texttt{deepseek-v4-flash} was routed to v4.1-Flash in a provider update
on 2026-09-10; all reported cells for this model use v4.1-Flash
(accessed 2026-09-10/11). Cells for glm-5.2 and qwen3.8-flash were
collected 2026-09-07 and are unaffected; the serving identifier remained
qwen3.8-flash throughout, as identified by the serving provider (the
same disclosure we give for the deepseek arm). Earlier v4-Flash runs are
retained only as a version-contrast arm and are not part of the reported
results. The hy3 replication arm (not part of the main panel) was collected
2026-09-11 (HiddenBench) and 2026-10-22 (Task Allocation) via the
provider's MaaS endpoint with thinking disabled. A re-probe of 30
HiddenBench cells (tasks 1--15, group chat and vote) on 2026-10-22 found
the group-chat arm within sampling drift of September (mean post-accuracy
0.483 on 2026-09-11 vs.\ 0.467 on 2026-10-22) and the vote arm at the
same floor result on all 15 tasks. We therefore treat the two windows as
one serving version.

\textbf{Artifact inventory} (anonymized): frozen task instances for both
structures; the five-mode protocol layer and batch runners with exact
model identifiers, temperatures, round budget and endpoint-version
notes; every analysis script that produces each number and table,
including the statistics conventions above and the bootstrap script with
its fixed seed; the per-task table and reproduction script behind the disclosure-instruction ablation; the infrastructure-degradation cell list; the
HiddenBench raw-text capture run used to attribute empty votes (the main
batch stored parsed choices); and the full-transcript group-chat capture
behind Table~\ref{tab:share} together with the sharing-analysis script and
its cached embeddings. Per-cell raw
execution logs exceed the supplementary size cap and are omitted. Every
reported number recomputes from the included per-cell metrics, votes and
captured transcripts. No
author-identifying links or preprint versions are included or linked.

\subsection{Pairwise tests}
The Holm-adjusted contrasts against group chat in \S{}4.1--\S{}4.2 are in Tables~\ref{tab:t2} (HiddenBench) and~\ref{tab:ta_tests} (Task Allocation).
\input{tab_t2}
\input{tab_ta_tests}
\FloatBarrier
\input{tables_appendix}

\section{Mechanism test with a ceiling-calibrated null}\label{b.-mechanism-test-with-a-ceiling-calibrated-null}

The discussion gain (group minus individual performance) is bounded
above by the remaining headroom, so raw correlations between the gain
and individual performance are not by themselves informative. We
therefore calibrate against a \textbf{pure-ceiling null}: a simulation
that keeps the observed individual performance values and the observed
gain distribution but removes any dependence between them, applying the
same upper bound. The relation remains beyond what the ceiling alone
produces in three of the seven model $\times$ domain combinations (r = $-0.81$, p
= 0.0002; r = $-0.68$, p = 0.0005; r = $-0.58$, p = 0.019), is borderline in
a fourth (p = 0.057), and is indistinguishable from the ceiling in the
remaining three. In the allocation domain the slope is below one for all three models: it is positive and sub-proportional for deepseek-flash (v4.1) and glm-5.2 ($+0.12$ and $+0.45$) and negative for qwen3.8-flash ($-0.28$), as the mechanism predicts in the former two. Note that glm-5.2's row is ceiling-consistent, so only deepseek-flash (v4.1)'s slope carries mechanism evidence here. We report this as
a partial, model-dependent relation. The cell-level simulation is Table~\ref{tab:null}.
\input{tab_null}

\section{Robustness and deployment details}

\subsection{Robustness}\label{robustness}

\emph{Temperature.} We re-ran glm (all five modes) and deepseek-flash (v4.1)/qwen (group
chat + voting) on tasks 1--15 at temperature 0.3 and 0.7 (270 cells; the main batch is 0.5).
The group-chat advantage is stable across 0.3/0.5/0.7 for glm (gc
0.80/0.80/0.73 with voting at 0.00 at all three temperatures) and for
deepseek-flash (gc 0.60/0.47/0.67 with voting at 0.07/0.07/0.00). qwen3.8-flash
keeps the advantage at 0.3 (gc 0.20 vs.\ 0.00) but ties voting at 0.7
(0.133 each) on this 15-task subset (Appendix Table~\ref{tab:temp}).
Middle-tier modes reorder between the two temperatures for glm-5.2
(manager-DM 0.40 vs.\ pipeline 0.27 at 0.3; 0.40 vs.\ 0.53 at 0.7) but
never approach group chat or fall to voting level.
\input{tab_temp}

The Task Allocation temperature arm (140 cells over games 0--9; its
deepseek portion predates the serving update, \S{}A) shows the same
top-rank stability: group chat ranks first at all three temperatures for
deepseek-flash, the model probed over the full mode set (NR 92.5/92.8/79.6
at 0.3/0.5/0.7 vs voting 41.8/56.0/55.8 on the same ten games). glm-5.2
and qwen3.8-flash were probed for group chat only on this arm (NR
54.6/58.5/63.5 and 54.2/58.7/45.4); their voting arms were not re-run.

\emph{Rounds.} glm achieves identical per-task outcomes at 2 and 3
rounds (10/10 tasks); deepseek-flash (v4.1)/qwen degrade with more rounds (multi-round
broadcasting amplifies conformity). Fixed two rounds is therefore
sufficient for the primary model and avoids the degradation seen in the
weaker arms.

\emph{Disclosure instruction.} A 65-task same-day ablation
(Table~\ref{tab:nodisc}) shows the prompt strengthens group chat without being required.
Removing it lowers group-correct for deepseek-flash (v4.1) and glm-5.2
(CIs exclude 0); for qwen3.8-flash the drop is significant across calendar
days but unresolved on the same-day pair. Without it, group chat still
beats voting for all three models. A same-day with-instruction rerun
matches the study rates for deepseek (0.754) and glm (0.923); qwen
($0.308$ vs $0.415$) stays within noise. An earlier one-task pilot
(task 2: pre $0.0\rightarrow 0.0$ without the instruction) had overstated
the dependence. Numeric tasks elicit private quantities without this
prompt (\S{}3.3).
\input{tab_nodisc}

\emph{Dual sampling.} Tasks 1--10 were re-run end-to-end after the main
batch under identical configuration; the two samples agree at the task
level for the primary comparisons (both batches: glm gc $\geq$ vote on 10/10
tasks), bounding single-run noise.

\emph{Fourth-model replication.} A fourth flash-class model from a fourth
vendor (hy3, Tencent Hunyuan; same protocol, collected
September--October 2026) reproduces the inversion: voting ranks second of
five on Task Allocation (NR 56.6 low-IA, 54.9 high-IA, behind group chat
in both) and last on HiddenBench (group-correct 0.015 vs.\ group chat
0.538).

\emph{Fact sharing in discussion.} A dedicated full-transcript re-run of
the group-chat arm (65 tasks, three models, same protocol) lets us check
the pooling mechanism at the transcript level: whether each hidden fact's
content appears in the discussion at all. Solved tasks surface more
hidden facts than failed ones for all three models, significantly when
pooled (Table~\ref{tab:share}). The detector and its calibration are
described in the table notes; a verbatim lexical variant is a strict
lower bound with the same qualitative direction.
\input{tab_share}

\subsection{Protocol-layer deployment notes}\label{protocol-layer-deployment-notes}

\begin{itemize}
\tightlist
\item
  \textbf{Disclosure prompting amplifies narrative discussion.} Removing
  the content-directed instruction (``state facts others most likely
  lack'') lowers HiddenBench group-correct, but group chat still beats
  voting (Table~\ref{tab:nodisc}). Include it; do not treat it as the source of the
  communication gain.
\item
  \textbf{Deterministic feasibility gates} (tested in the Task
  Allocation domain) repair constraint violations without harming good
  behavior (a cheap deployment insurance for manager-finalized
  allocations).
\item
  \textbf{Cost-quality frontier.} Two exchange rounds capture
  essentially all discussion value for the primary model (identical
  outcomes at 2 vs 3 rounds); additional rounds added noise for weaker
  models. Fixed small budgets dominate open-ended deliberation in cost
  terms (Table~\ref{tab:cost}).
\end{itemize}
\input{tables_c}

\subsection{Additional related work}\label{positioning-summary-table}
The multi-agent LLM literature studies coordination frameworks and communication topologies \citep{hong2024metagpt,qian2024chatdev,chen2024agentverse,li2023camel,wu2024autogen,qian2025scaling,dang2025orchestration,liu2024dylan,zhang2025gdesigner}; debate and aggregation strategies \citep{du2024debate,liang2024divergent,smit2024mad,chen2024reconcile,wang2023selfconsistency,chen2024usc}; the cost and efficiency of communication \citep{zhang2025cut,chen2025optima,ann2026interaction}; and the analysis of where such systems fail \citep{cemri2025fail,sharma2024sycophancy,zheng2024selectors}. Findings on human groups (the collective preference for shared information and the hidden-profile literature \citep{stasser1985pooling,stasser1989sampling,stasser1992discovery,wittenbaum1999mutual,schulz2000biased,schulz2012synergy,dedreu2008motivated} and the theory of group aggregation \citep{grofman1988rousseau,ladha1992condorcet,list2001epistemic}) supply the reference points we build on, as do media-richness accounts of channel--task fit \citep{daft1986organizational,dennis1999rethinking}. Benchmarks and agentic settings provide the task material \citep{liu2024agentbench,mialon2024gaia,li2025hiddenbench,wang2026deliberative,park2023generative}, while general reasoning and self-correction results bound what aggregation can be expected to repair \citep{wei2023cot,shinn2023reflexion,madaan2023selfrefine,huang2024selfcorrect}.

\subsection{Future work}\label{future-work}

\begin{itemize}
\tightlist
\item
  Consensus-aware protocols and adaptive round budgets.
\item
  A broader model panel (international + open-weight) for the capability
  $\times$ structure interaction.
\item
  Additional task structures along the asymmetry axis (organizational
  constraint tasks, mixed public/private regimes).
\item
  Human-subject comparison studies using the same protocol layer.
\end{itemize}
\end{document}

%% file: math_commands.tex
\usepackage{amsmath,amsfonts,bm}

\def\eqref#1{equation~\ref{#1}}

\def\1{\bm{1}}

\DeclareMathAlphabet{\mathsfit}{\encodingdefault}{\sfdefault}{m}{sl}
\SetMathAlphabet{\mathsfit}{bold}{\encodingdefault}{\sfdefault}{bx}{n}



%% file: tab_position.tex
\begin{table}[ht]
\caption{Positioning against single-structure studies of multi-agent communication.}
\label{tab:position}
\begin{center}
\small
\setlength{\tabcolsep}{0.2cm}
\begin{tabular*}{\linewidth}{@{\hspace{0.1cm}\extracolsep{\fill}}
  >{\raggedright\arraybackslash}p{0.22\linewidth}
  >{\raggedright\arraybackslash}p{0.15\linewidth}
  >{\raggedright\arraybackslash}p{0.13\linewidth}
  >{\raggedright\arraybackslash}p{0.15\linewidth}
  >{\raggedright\arraybackslash}p{0.15\linewidth}
  @{\hspace{0.1cm}}}
\toprule
\textbf{Work} & \textbf{Task structure} & \textbf{Modes} & \textbf{Finding} & \textbf{Our delta} \\
\midrule
Interaction Tax\newline\citep{ann2026interaction} & full information & solo vs multi-agent workflows & comm can be tax & zero-asymmetry endpoint \\
Debate or Vote\newline\citep{choi2025debate} & full-info reasoning & debate vs vote & vote $\approx$ debate & add the structure axis \\
HiddenBench\newline\citep{li2025hiddenbench} & hidden profile & discussion & discussion helps & add ranking + weak contrast \\
\textbf{This paper} & weak vs strong complementarity & 5 modes $\times$ 3 models & voting rank flips & two-endpoint contrast \\
\bottomrule
\end{tabular*}
\\[0.5ex]
\parbox{\linewidth}{\footnotesize\raggedright\textit{Notes.} ``Our delta'' names what this paper adds relative to each row's design: the missing endpoint, axis, or contrast.}
\end{center}
\end{table}

%% file: tab_hb_main.tex
\begin{table}[t]
\caption{HiddenBench results (strongly complementary; 65 tasks).}
\label{tab:hb_main}
\begin{center}
\small
\begin{tabular*}{\linewidth}{@{\extracolsep{\fill}}llrrrr}
\toprule
\textbf{Model} & \textbf{Mode} & \textbf{Post acc.} & \textbf{Group-correct} & \textbf{Unanimous} & \textbf{Pre acc.} \\
\midrule
deepseek-flash (v4.1) & Group chat & 0.758 & 0.754 & 0.738 & 0.123 \\
deepseek-flash (v4.1) & Vote & 0.108 & 0.015 & 0.015 & 0.108 \\
deepseek-flash (v4.1) & Pipeline & 0.415 & 0.415 & 0.415 & 0.131 \\
deepseek-flash (v4.1) & Manager DM & 0.431 & 0.431 & 0.431 & 0.123 \\
deepseek-flash (v4.1) & Debate & 0.477 & 0.431 & 0.385 & 0.138 \\
\midrule
glm-5.2 & Group chat & 0.931 & 0.923 & 0.923 & 0.177 \\
glm-5.2 & Vote & 0.146 & 0.015 & 0.000 & 0.146 \\
glm-5.2 & Pipeline & 0.646 & 0.646 & 0.646 & 0.173 \\
glm-5.2 & Manager DM & 0.554 & 0.554 & 0.554 & 0.154 \\
glm-5.2 & Debate & 0.581 & 0.538 & 0.462 & 0.169 \\
\midrule
qwen3.8-flash & Group chat & 0.415 & 0.415 & 0.415 & 0.131 \\
qwen3.8-flash & Vote & 0.142 & 0.031 & 0.015 & 0.142 \\
qwen3.8-flash & Pipeline & 0.369 & 0.369 & 0.369 & 0.131 \\
qwen3.8-flash & Manager DM & 0.277 & 0.277 & 0.277 & 0.165 \\
qwen3.8-flash & Debate & 0.319 & 0.323 & 0.262 & 0.135 \\
\bottomrule
\end{tabular*}
\\[0.5ex]
\parbox{\linewidth}{\footnotesize\raggedright\textit{Notes.} Group-correct is the fraction of tasks on which a strict majority of the four agents post the correct option after communication; unanimous requires all four. Pre is before communication. Vote rows aggregate the pre-communication answers, so for that mode post and pre accuracy coincide by construction. Deepseek rows are v4.1.}
\end{center}
\end{table}

%% file: tab_ta_main.tex
\begin{table}[t]
\caption{Task Allocation results (weakly complementary; 30 games).}
\label{tab:ta_main}
\begin{center}
\small
\begin{tabular*}{\linewidth}{@{\extracolsep{\fill}}lrrr}
\toprule
\textbf{Mode} & \textbf{deepseek-flash (v4.1)} & \textbf{glm-5.2} & \textbf{qwen3.8-flash} \\
\midrule
Group chat & 90.2 $[82.59, 95.25]$ & 69.7 $[56.45, 81.45]$ & 55.7 $[46.92, 63.88]$ \\
Vote & 49.2 $[38.88, 58.78]$ & 53.1 $[45.65, 59.92]$ & 53.8 $[47.61, 59.45]$ \\
Pipeline & 49.0 $[41.68, 55.86]$ & 44.4 $[36.48, 51.87]$ & 42.5 $[37.25, 47.77]$ \\
Manager DM & 54.1 $[46.84, 60.52]$ & 50.6 $[43.26, 57.62]$ & 41.6 $[36.37, 47.26]$ \\
Debate & 53.2 $[44.72, 61.06]$ & 52.8 $[47.11, 58.47]$ & 43.7 $[38.55, 49.12]$ \\
\bottomrule
\end{tabular*}
\\[0.5ex]
\parbox{\linewidth}{\footnotesize\raggedright\textit{Notes.} Mean normalized reward (NR, 0--100) versus the deterministic ILP optimum. Deepseek cells are v4.1; glm/qwen use the unchanged provider versions. Bootstrap 95\% intervals are in brackets.}
\end{center}
\end{table}

%% file: fig_results.tex
\begin{figure}[!t]
\centering
\includegraphics[width=\linewidth]{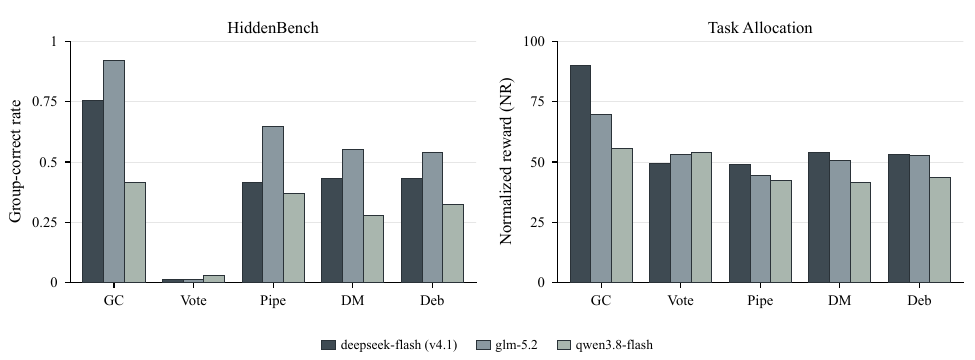}
\caption{Per-mode performance by model in both task structures. Left: HiddenBench group-correct rate. Right: Task Allocation normalized reward (NR). Group chat is strongest in both; voting collapses only under hidden profiles.}
\label{fig:f1}
\end{figure}

\begin{figure}[!t]
\centering
\includegraphics[width=\linewidth]{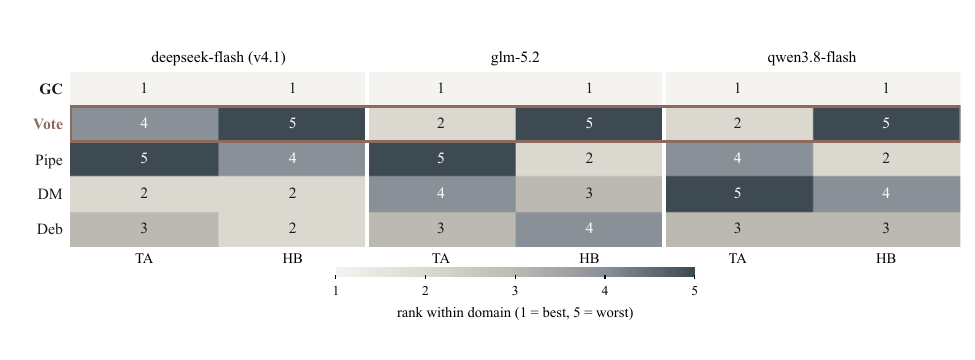}
\caption{Cross-domain rank inversion of independent voting. Cell colour and number give each mode's rank within a domain (1 = best of five; ties share the better rank and subsequent ranks are skipped), computed per model. Voting is mid-pack under weak complementarity (rank 2 for glm-5.2 and qwen3.8-flash, 4 for deepseek-flash (v4.1)) and last under hidden profiles in all three models. Independent voting, the mode under test in the cross-domain contrast, is highlighted; the remaining modes are shown for context.}
\label{fig:f2}
\end{figure}

%% file: tab_t2.tex
\begin{table}[ht]
\caption{HiddenBench pairwise tests.}
\label{tab:t2}
\begin{center}
\small
\begin{tabular*}{\linewidth}{@{\extracolsep{\fill}}llrrr}
\toprule
\textbf{Model} & \textbf{Contrast} & \textbf{raw $p$} & \textbf{Holm $p$} & \textbf{Cohen's $d$} \\
\midrule
deepseek-flash (v4.1) & GC vs Vote & 9.33e-10 & 3.73e-09 & 1.41 \\
deepseek-flash (v4.1) & GC vs pipeline & 1.14e-05 & 3.42e-05 & 0.62 \\
deepseek-flash (v4.1) & GC vs manager DM & 2.58e-05 & 5.15e-05 & 0.60 \\
deepseek-flash (v4.1) & GC vs debate & 2.85e-04 & 2.85e-04 & 0.54 \\
\multicolumn{5}{l}{\footnotesize Friedman $\chi^2$ = 65.69 (df = 4, $N$ = 65)} \\
\midrule
glm-5.2 & GC vs Vote & 2.85e-12 & 1.2e-11 & 2.70 \\
glm-5.2 & GC vs pipeline & 1.44e-05 & 1.44e-05 & 0.61 \\
glm-5.2 & GC vs manager DM & 8.94e-07 & 2.52e-06 & 0.78 \\
glm-5.2 & GC vs debate & 8.39e-07 & 2.52e-06 & 0.84 \\
\multicolumn{5}{l}{\footnotesize Friedman $\chi^2$ = 107.98 (df = 4, $N$ = 65)} \\
\midrule
qwen3.8-flash & GC vs Vote & 1.58e-05 & 6.3e-05 & 0.61 \\
qwen3.8-flash & GC vs pipeline & 0.439 & 0.439 & 0.10 \\
qwen3.8-flash & GC vs manager DM & 0.039 & 0.117 & 0.27 \\
qwen3.8-flash & GC vs debate & 0.100 & 0.199 & 0.21 \\
\multicolumn{5}{l}{\footnotesize Friedman $\chi^2$ = 18.1 (df = 4, $N$ = 65)} \\
\bottomrule
\end{tabular*}
\\[0.5ex]
\parbox{\linewidth}{\footnotesize\raggedright\textit{Notes.} Two-sided Wilcoxon signed-rank on per-task post-communication accuracy, with paired Cohen's $d$. Holm values are step-down adjusted (a running maximum). GC = group chat.}
\end{center}
\end{table}

%% file: tab_ta_tests.tex
\begin{table}[ht]
\caption{Task Allocation pairwise tests (30 low-asymmetry games).}
\label{tab:ta_tests}
\begin{center}
\small
\begin{tabular*}{\linewidth}{@{\extracolsep{\fill}}lrrr}
\toprule
\textbf{Contrast} & \textbf{deepseek-flash (v4.1)} & \textbf{glm-5.2} & \textbf{qwen3.8-flash} \\
\midrule
Group chat vs. Vote & $+41.0$ (5.7e-07 / 2.0e-06) & $+16.6$ (0.018 / 0.072) & $+1.9$ (0.452 / 0.452) \\
Group chat vs. pipeline & $+41.2$ (1.7e-06 / 5.0e-06) & $+25.3$ (0.021 / 0.072) & $+13.1$ (0.013 / 0.040) \\
Group chat vs. manager DM & $+36.1$ (2.8e-06 / 5.0e-06) & $+19.1$ (0.019 / 0.072) & $+14.1$ (0.005 / 0.020) \\
Group chat vs. debate & $+36.9$ (1.7e-06 / 5.0e-06) & $+16.9$ (0.023 / 0.072) & $+12.0$ (0.022 / 0.044) \\
\midrule
Friedman $\chi^2$ ($p$) & 55.42 (2.7e-11) & 25.61 (3.8e-05) & 25.17 (4.6e-05) \\
\bottomrule
\end{tabular*}
\\[0.5ex]
\parbox{\linewidth}{\footnotesize\raggedright\textit{Notes.} Cells report the mean NR difference (group chat minus the listed mode) with raw / Holm $p$ from four within-model Wilcoxon tests. The bottom row is the Friedman omnibus. Deepseek cells are v4.1.}
\end{center}
\end{table}

%% file: tables_appendix.tex

\subsection{Calibration and effect size}
Table~\ref{tab:calib} is the HiddenBench protocol check cited from the introduction and from \S{}4.1.
Table~\ref{tab:d_cross} is the scale-free group-chat advantage over voting in \S{}4.2.
Table~\ref{tab:hb_ci} reports the HiddenBench headline cells with percentile bootstrap intervals (\S{}4.1).

\begin{table}[ht]
\caption{HiddenBench calibration against the reference implementation report.}
\label{tab:calib}
\begin{center}
\small
\begin{tabular*}{\linewidth}{@{\extracolsep{\fill}}lll}
\toprule
\textbf{Check} & \textbf{Ours} & \textbf{Reference} \\
\midrule
HiddenBench, per-task solve pattern & 55 exact / 2 partial / 6 unsolved & same pattern \\
HiddenBench, per-task agreement with the reference & 60 of 63 (95.2\%) & --- \\
HiddenBench, tasks unsolved by every mode & same six tasks & same six tasks \\
\bottomrule
\end{tabular*}
\\[0.5ex]
\parbox{\linewidth}{\footnotesize\raggedright\textit{Notes.} Agreement is computed per task on the frozen instances against the reference implementation report, which covers 63 of the 65 tasks. See \S{}3.3 and \S{}4.1.}
\end{center}
\end{table}

\begin{table}[ht]
\caption{Standardized effect size for the group-chat advantage over voting.}
\label{tab:d_cross}
\begin{center}
\small
\begin{tabular*}{\linewidth}{@{\extracolsep{\fill}}lccc}
\toprule
\textbf{Model} & \textbf{HiddenBench (strong)} & \textbf{Task Allocation (weak)} & \textbf{Ratio} \\
\midrule
deepseek-flash (v4.1) & 1.41 & 1.32 & 1.1 \\
glm-5.2 & 2.70 & 0.45 & 6.0 \\
qwen3.8-flash & 0.61 & 0.06 & 10.2 \\
\bottomrule
\end{tabular*}
\\[0.5ex]
\parbox{\linewidth}{\footnotesize\raggedright\textit{Notes.} Cohen's $d$ is computed within each domain. Ratio is HiddenBench $d$ divided by Task Allocation $d$. The flattening is model-dependent: $6.0\times$ for glm-5.2, $10.2\times$ for qwen3.8-flash, and $1.1\times$ for deepseek-flash (v4.1).}
\end{center}
\end{table}
\begin{table}[ht]
\caption{HiddenBench headline cells with bootstrap 95\% intervals.}
\label{tab:hb_ci}
\begin{center}
\small
\begin{tabular*}{\linewidth}{@{\extracolsep{\fill}}llll}
\toprule
\textbf{Model} & \textbf{Group chat} & \textbf{Vote} & \textbf{Group chat $-$ Vote} \\
\midrule
deepseek-flash (v4.1) & 0.754 $[0.646, 0.846]$ & 0.015 $[0.000, 0.046]$ & $+0.738$ $[+0.615, +0.846]$ \\
glm-5.2 & 0.923 $[0.846, 0.985]$ & 0.015 $[0.000, 0.046]$ & $+0.908$ $[+0.831, +0.969]$ \\
qwen3.8-flash & 0.415 $[0.292, 0.538]$ & 0.031 $[0.000, 0.077]$ & $+0.385$ $[+0.262, +0.508]$ \\
\bottomrule
\end{tabular*}
\\[0.5ex]
\parbox{\linewidth}{\footnotesize\raggedright\textit{Notes.} Group-correct is the strict majority of the four agents and the paired difference is computed per task on the frozen instances. Intervals are percentile bootstrap (10,000 resamples, fixed seed), the same caliber as the Task Allocation intervals of Table~\ref{tab:ta_main}.}
\end{center}
\end{table}
\FloatBarrier

\subsection{Dose-response}
Table~\ref{tab:ia_axis} is the primary within-domain contrast in \S{}4.3: 30 low-IA vs.\ 33 high-IA games.
Table~\ref{tab:dose_ci} reports the same $\Delta$NR with percentile bootstrap intervals, at the same caliber as Tables~\ref{tab:ta_main} and~\ref{tab:hb_ci}.
Table~\ref{tab:t4} is the 16/14 split inside the 30-game low band, under both deepseek serving versions.
Table~\ref{tab:hbdose} is the HiddenBench hidden-fact split in \S{}4.3.

\begin{table}[ht]
\caption{Exploratory within-domain axis check on Task Allocation.}
\label{tab:ia_axis}
\begin{center}
\small
\begin{tabular*}{\linewidth}{@{\extracolsep{\fill}}llrrrrr}
\toprule
\textbf{Model} & \textbf{Band} & \textbf{$n$} & \textbf{GC} & \textbf{Vote} & \textbf{GC $-$ Vote} & \textbf{Vote rank} \\
\midrule
deepseek-flash (v4.1) & low IA & 30 & 90.17 & 49.18 & 40.98 & 4 \\
deepseek-flash (v4.1) & high IA & 33 & 93.75 & 40.98 & 52.77 & 2 \\
glm-5.2 & low IA & 30 & 69.71 & 53.11 & 16.60 & 2 \\
glm-5.2 & high IA & 33 & 69.89 & 43.77 & 26.11 & 2 \\
qwen3.8-flash & low IA & 30 & 55.68 & 53.76 & 1.92 & 2 \\
qwen3.8-flash & high IA & 33 & 57.09 & 64.51 & $-7.42$ & 1 \\
\bottomrule
\end{tabular*}
\\[0.5ex]
\parbox{\linewidth}{\footnotesize\raggedright\textit{Notes.} Games split by informational asymmetry (low-band median IA 0.146, $n=30$; high-band median IA 0.798, $n=33$), holding task family, metric, generator and ILP target fixed. GC and Vote are mean normalized reward. One-sided Mann--Whitney on per-game GC $-$ Vote: deepseek-flash (v4.1) $p=0.043$, glm-5.2 $p=0.33$, qwen3.8-flash $p=0.95$. Friedman tests are significant in every band ($p<10^{-4}$). The high-asymmetry band was originally collected for gating.}
\end{center}
\end{table}

\begin{table}[ht]
\caption{Within-domain dose contrast with bootstrap intervals (Task Allocation).}
\label{tab:dose_ci}
\begin{center}
\small
\begin{tabular*}{\linewidth}{@{\extracolsep{\fill}}llrrr}
\toprule
\textbf{Model} & \textbf{Band} & \textbf{$n$} & \textbf{$\Delta$NR} & \textbf{95\% CI} \\
\midrule
deepseek-flash (v4.1) & low IA & 30 & 40.98 & $[+30.11, +51.98]$ \\
deepseek-flash (v4.1) & high IA & 33 & 52.77 & $[+43.59, +61.70]$ \\
glm-5.2 & low IA & 30 & 16.60 & $[+3.28, +28.64]$ \\
glm-5.2 & high IA & 33 & 26.11 & $[+9.27, +42.06]$ \\
qwen3.8-flash & low IA & 30 & 1.92 & $[-9.37, +13.06]$ \\
qwen3.8-flash & high IA & 33 & $-7.42$ & $[-16.75, +1.23]$ \\
\bottomrule
\end{tabular*}
\\[0.5ex]
\parbox{\linewidth}{\footnotesize\raggedright\textit{Notes.} $\Delta$NR = group chat minus voting, paired per game; intervals are percentile bootstrap (10,000 resamples, fixed seed), the same caliber as Tables~\ref{tab:ta_main} and~\ref{tab:hb_ci}. Bands are those of Table~\ref{tab:ia_axis} (30 low-asymmetry vs.\ 33 high-asymmetry games). The intervals exclude 0 in both bands for deepseek-flash (v4.1) and glm-5.2, and in neither band for qwen3.8-flash, whose high-band point estimate is the wrong sign. The lower-resolution 16/14 split of Table~\ref{tab:t4} has wider intervals: they exclude 0 for deepseek-flash (v4.1) in both sub-bands and for glm-5.2 in the upper sub-band alone.}
\end{center}
\end{table}

\begin{table}[ht]
\caption{Task Allocation asymmetry gradient under both deepseek provider versions.}
\label{tab:t4}
\begin{center}
\small
\begin{tabular*}{\linewidth}{@{\extracolsep{\fill}}llrrrr}
\toprule
\textbf{Cohort} & \textbf{Model} & \textbf{$\Delta$NR low-16} & \textbf{$\Delta$NR high-14} & \textbf{MWU $p$} & \textbf{$n$} \\
\midrule
v4-Flash & deepseek & 24.2 & 45.1 & 0.0386 & 16/14 \\
v4-Flash & glm & 13.4 & 20.3 & 0.6535 & 16/14 \\
v4-Flash & qwen & $-1.6$ & 6.0 & 0.1857 & 16/14 \\
v4-Flash & model-average & 12.0 & 23.8 & 0.0422 & 16/14 \\
v4.1-Flash & deepseek & 43.0 & 38.7 & 0.5414 & 16/14 \\
v4.1-Flash & glm & 13.4 & 20.3 & 0.6535 & 16/14 \\
v4.1-Flash & qwen & $-1.6$ & 6.0 & 0.1857 & 16/14 \\
v4.1-Flash & model-average & 18.2 & 21.7 & 0.1971 & 16/14 \\
\bottomrule
\end{tabular*}
\\[0.5ex]
\parbox{\linewidth}{\footnotesize\raggedright\textit{Notes.} $\Delta$NR = group chat minus voting. Cohorts differ only in the deepseek serving (v4-Flash vs v4.1-Flash; glm and qwen unchanged). This is a 16/14 split at the IA median \emph{inside} the 30-game low band, not the primary 30-vs-33 low/high-band contrast of Table~\ref{tab:ia_axis}. The gradient is significant only under v4-Flash, so we treat this check as exploratory (\S{}4.3).}
\end{center}
\end{table}

\begin{table}[ht]
\caption{HiddenBench dose: group-correct by number of hidden facts.}
\label{tab:hbdose}
\begin{center}
\small
\begin{tabular*}{\linewidth}{@{\extracolsep{\fill}}lrrr}
\toprule
\textbf{Model} & \textbf{3 hidden facts} & \textbf{4 hidden facts} & \textbf{Fisher $p$} \\
\midrule
deepseek-flash (v4.1) & 3/7 & 46/58 & 0.0561 \\
glm-5.2 & 4/7 & 56/58 & 0.0073 \\
qwen3.8-flash & 3/7 & 24/58 & 1.0 \\
\bottomrule
\end{tabular*}
\\[0.5ex]
\parbox{\linewidth}{\footnotesize\raggedright\textit{Notes.} Fisher exact test on group-chat group-correct.}
\end{center}
\end{table}
\FloatBarrier

%% file: tab_null.tex
\begin{table}[ht]
\caption{Ceiling-calibrated correlation between individual informativeness and discussion gain.}
\label{tab:null}
\begin{center}
\small
\begin{tabular*}{\linewidth}{@{\extracolsep{\fill}}llrclrr}
\toprule
\textbf{Domain} & \textbf{Model} & \textbf{$n$} & \textbf{$r$} & \textbf{pure-ceiling null 95\% interval} & \textbf{$p$} & \textbf{slope} \\
\midrule
Task Allocation & deepseek-flash (v4.1) & 30 & $-0.808$ & $[-0.653, -0.043]$ & 0.0002 & $+0.119$ \\
Task Allocation & glm-5.2 & 30 & $-0.313$ & $[-0.407, +0.327]$ & 0.126 & $+0.446$ \\
Task Allocation & qwen3.8-flash & 30 & $-0.678$ & $[-0.385, +0.364]$ & 0.0005 & $-0.282$ \\
HiddenBench & deepseek-flash (v4.1) & 65 & $-0.363$ & $[-0.394, +0.002]$ & 0.057 & $-0.017$ \\
HiddenBench & glm-5.2 & 65 & $-0.579$ & $[-0.567, -0.221]$ & 0.019 & $+0.052$ \\
HiddenBench & qwen3.8-flash & 65 & $+0.035$ & $[-0.286, +0.040]$ & 0.891 & $+1.074$ \\
HiddenBench & hy3 & 65 & $-0.172$ & $[-0.310, +0.046]$ & 0.349 & $+0.498$ \\
\bottomrule
\end{tabular*}
\\[0.5ex]
\parbox{\linewidth}{\footnotesize\raggedright\textit{Notes.} The null preserves observed individual-accuracy values and the gain distribution, breaks their dependence, and applies the same upper bound. $p$ values are two-sided. Slope is the regression of the group outcome on the individual baseline. Reading a row: an observed $r$ outside the null interval means the gain--informativeness relation exceeds what the ceiling bound alone induces; inside the interval it is consistent with a pure ceiling. Three of seven combinations lie beyond the null, one is borderline, and three match the ceiling. The HiddenBench hy3 arm is used only in this test: hy3 (Tencent Hunyuan) is a fourth flash-class model outside the main panel; its Task Allocation batch (2026-10-22) was completed after the main panel was fixed, and its HiddenBench batch was collected contemporaneously with the main panel (2026-09-11) and re-probed on 2026-10-22 (Appendix~A).}
\end{center}
\end{table}
\FloatBarrier

%% file: tab_temp.tex
\begin{table}[ht]
\caption{HiddenBench temperature robustness (tasks 1--15).}
\label{tab:temp}
\begin{center}
\small
\begin{tabular*}{\linewidth}{@{\extracolsep{\fill}}llrr}
\toprule
\textbf{Model} & \textbf{Temperature} & \textbf{Mode} & \textbf{Group-correct} \\
\midrule
deepseek-flash (v4.1) & 0.3 & Group chat & 0.6 \\
deepseek-flash (v4.1) & 0.3 & Vote & 0.067 \\
deepseek-flash (v4.1) & 0.7 & Group chat & 0.667 \\
deepseek-flash (v4.1) & 0.7 & Vote & 0.0 \\
glm-5.2 & 0.3 & Group chat & 0.8 \\
glm-5.2 & 0.3 & Vote & 0.0 \\
glm-5.2 & 0.7 & Group chat & 0.733 \\
glm-5.2 & 0.7 & Vote & 0.0 \\
qwen3.8-flash & 0.3 & Group chat & 0.2 \\
qwen3.8-flash & 0.3 & Vote & 0.0 \\
qwen3.8-flash & 0.7 & Group chat & 0.133 \\
qwen3.8-flash & 0.7 & Vote & 0.133 \\
\bottomrule
\end{tabular*}
\\[0.5ex]
\parbox{\linewidth}{\footnotesize\raggedright\textit{Notes.} Fifteen-task subset; group-correct as in the main HiddenBench table.}
\end{center}
\end{table}

%% file: tab_nodisc.tex
\begin{table}[ht]
\caption{HiddenBench disclosure-instruction ablation (65 tasks).}
\label{tab:nodisc}
\begin{center}
\small
\begin{tabular*}{\linewidth}{@{\extracolsep{\fill}}lrrrrr}
\toprule
\textbf{Model} & \textbf{Study w/} & \textbf{Same-day w/} & \textbf{Same-day w/o} & \textbf{$\Delta$ w/o$-$w/} & \textbf{GC$-$Vote w/o} \\
\midrule
deepseek-flash (v4.1) & 0.754 & 0.754 & 0.477 & $-0.277$ & $+0.462$ \\
glm-5.2 & 0.923 & 0.923 & 0.800 & $-0.123$ & $+0.738$ \\
qwen3.8-flash & 0.415 & 0.308 & 0.215 & $-0.092$ & $+0.200$ \\
\bottomrule
\end{tabular*}
\\[0.5ex]
\parbox{\linewidth}{\footnotesize\raggedright\textit{Notes.} Group-correct (strict majority) on the official 65 tasks. Same-day arms: with vs.\ without the disclosure instruction, plus a same-day voting baseline (no exchange). Negative $\Delta$ = group chat worse without the instruction. Bootstrap 95\% CIs for $\Delta$ (same-day): deepseek $[-0.400, -0.154]$, glm $[-0.200, -0.046]$, qwen $[-0.215, +0.031]$ (includes 0). CIs for GC$-$vote without instruction: $+0.462$ $[+0.338, +0.585]$, $+0.738$ $[+0.615, +0.846]$, $+0.200$ $[+0.108, +0.308]$. Qwen's cross-day drop is $-0.200$ $[-0.323, -0.077]$. Deepseek and glm same-day with-instruction rates match the study panel; qwen $0.308$ vs $0.415$ is within noise.}
\end{center}
\end{table}

%% file: tab_share.tex
\begin{table}[ht]
\caption{Hidden-fact sharing in group-chat discussion, solved vs.\ failed tasks.}
\label{tab:share}
\begin{center}
\small
\begin{tabular*}{\linewidth}{@{\extracolsep{\fill}}lrrrrr}
\toprule
\textbf{Model} & \textbf{$n$} & \textbf{Solved} & \textbf{Failed} & \textbf{Share rate (solved)} & \textbf{Share rate (failed)} \\
\midrule
deepseek-flash (v4.1) & 65 & 52 & 13 & 0.446 & 0.340 \\
glm-5.2 & 65 & 59 & 6 & 0.434 & 0.292 \\
qwen3.8-flash & 64 & 21 & 43 & 0.349 & 0.213 \\
\midrule
Pooled & 194 & 132 & 62 & 0.425 & 0.247 \\
\bottomrule
\end{tabular*}
\\[0.5ex]
\parbox{\linewidth}{\footnotesize\raggedright\textit{Notes.} Share rate is the fraction of a task's hidden facts whose content appears in the two discussion rounds, detected by embedding similarity (text-embedding-v4, cosine $\geq 0.65$, accessed 2026-10-21; the threshold was calibrated on 35 hand-labeled fact$\times$cell pairs at 80\% accuracy with all seven errors false negatives, so the measure is conservative). Transcripts come from a dedicated full-transcript re-run of the group-chat arm (same protocol, temperature 0.5; group-correct on this re-run: 0.80 / 0.91 / 0.32 for deepseek / glm / qwen, within sampling drift of the main batch) and are stored truncated at 100 characters per turn, a further downward bias. One qwen cell excluded (connection errors). Two-sided Mann--Whitney on per-cell share rate, solved vs.\ failed: qwen $p=0.027$; deepseek $p=0.20$; glm $p=0.21$; pooled $p=2.4\mathrm{e}{-5}$. The three point estimates share the same sign; per-model power is limited where the outcome is skewed (glm has 6 failed cells; qwen has 21 solved). A verbatim lexical-overlap variant of the detector is a strict lower bound and shows the same direction for deepseek only.}
\end{center}
\end{table}

%% file: tables_c.tex
Table~\ref{tab:cost} averages cost and quality over the three models on Task Allocation.
Table~\ref{tab:cost_model} resolves Table~\ref{tab:cost} into per-model cells.
Table~\ref{tab:hb_health} reports adapter parse failures and per-cell wall-clock on HiddenBench.

\begin{table}[ht]
\caption{Communication cost and quality on Task Allocation.}
\label{tab:cost}
\begin{center}
\small
\begin{tabular*}{\linewidth}{@{\extracolsep{\fill}}lrrrrr}
\toprule
\textbf{Mode} & \textbf{Tokens} & \textbf{Cost (USD)} & \textbf{Wall-clock (s)} & \textbf{NR} & \textbf{NR per 1k tok.} \\
\midrule
Group chat & 73k & 0.0553 & 376 & 71.9 & 1.0 \\
Vote & 17k & 0.0134 & 93 & 52.0 & 3.0 \\
Pipeline & 18k & 0.0148 & 123 & 45.3 & 2.5 \\
Manager DM & 17k & 0.0136 & 97 & 48.8 & 2.8 \\
Debate & 42k & 0.0336 & 246 & 49.9 & 1.2 \\
\bottomrule
\end{tabular*}
\\[0.5ex]
\parbox{\linewidth}{\footnotesize\raggedright\textit{Notes.} Averages over three models (30 games each). Tokens are input plus output per cell. Dollar costs use vendor cache-miss list prices at 2026-09-16 (deepseek-flash (v4.1) off-peak; glm-5.2 and qwen3.8-flash converted from CNY at the PBOC USD/CNY mid-point 6.7628). The last column is mean NR per thousand tokens.}
\end{center}
\end{table}

\begin{table}[ht]
\caption{Per-model communication cost and quality on Task Allocation (30 games).}
\label{tab:cost_model}
\begin{center}
\small
\begin{tabular*}{\linewidth}{@{\extracolsep{\fill}}llrrrrr}
\toprule
\textbf{Model} & \textbf{Mode} & \textbf{Tokens} & \textbf{Cost (USD)} & \textbf{Wall-clock (s)} & \textbf{NR} & \textbf{NR per 1k tok.} \\
\midrule
deepseek-flash (v4.1) & Group chat & 86k & 0.0358 & 201 & 90.2 & 1.1 \\
deepseek-flash (v4.1) & Vote & 22k & 0.0103 & 63 & 49.2 & 2.3 \\
deepseek-flash (v4.1) & Pipeline & 24k & 0.0116 & 121 & 49.0 & 2.0 \\
deepseek-flash (v4.1) & Manager DM & 23k & 0.0107 & 70 & 54.1 & 2.4 \\
deepseek-flash (v4.1) & Debate & 56k & 0.0264 & 175 & 53.2 & 1.0 \\
\midrule
glm-5.2 & Group chat & 49k & 0.1186 & 426 & 69.7 & 1.4 \\
glm-5.2 & Vote & 10k & 0.0267 & 89 & 53.1 & 5.1 \\
glm-5.2 & Pipeline & 11k & 0.0297 & 109 & 44.4 & 4.0 \\
glm-5.2 & Manager DM & 10k & 0.0269 & 94 & 50.6 & 4.9 \\
glm-5.2 & Debate & 25k & 0.0668 & 241 & 52.8 & 2.1 \\
\midrule
qwen3.8-flash & Group chat & 86k & 0.0113 & 501 & 55.7 & 0.6 \\
qwen3.8-flash & Vote & 20k & 0.0033 & 126 & 53.8 & 2.7 \\
qwen3.8-flash & Pipeline & 20k & 0.0032 & 141 & 42.5 & 2.2 \\
qwen3.8-flash & Manager DM & 19k & 0.0032 & 126 & 41.6 & 2.1 \\
qwen3.8-flash & Debate & 46k & 0.0076 & 320 & 43.7 & 0.9 \\
\bottomrule
\end{tabular*}
\\[0.5ex]
\parbox{\linewidth}{\footnotesize\raggedright\textit{Notes.} Per-model view of Table~\ref{tab:cost}, which averages over the three models. Tokens are input plus output per cell; dollar costs use vendor cache-miss list prices at 2026-09-16 (deepseek-flash (v4.1) off-peak; glm-5.2 and qwen3.8-flash converted from CNY at the PBOC USD/CNY mid-point 6.7628). Token ratios are computed on unrounded counts: group chat costs $3.9\times$ voting in tokens for deepseek-flash (v4.1), $4.7\times$ for glm-5.2 and $4.4\times$ for qwen3.8-flash, and the absolute price level differs by an order of magnitude: glm-5.2's group-chat cell costs $10.5\times$ qwen3.8-flash's, at a higher NR.}
\end{center}
\end{table}

\begin{table}[ht]
\caption{HiddenBench execution health: parse failures and per-cell wall-clock.}
\label{tab:hb_health}
\begin{center}
\small
\begin{tabular*}{\linewidth}{@{\extracolsep{\fill}}lrrrrr}
\toprule
\textbf{Model} & \textbf{Cells} & \textbf{Agent calls} & \textbf{Parse failures} & \textbf{Mean (s)} & \textbf{Median (s)} \\
\midrule
deepseek-flash (v4.1) & 325 & 3,445 & 10 (2.9 per 1k) & 17.2 & 11.3 \\
glm-5.2 & 325 & 3,445 & 14 (4.1 per 1k) & 19.3 & 17.6 \\
qwen3.8-flash & 325 & 3,445 & 25 (7.3 per 1k) & 6.6 & 5.5 \\
\bottomrule
\end{tabular*}
\\[0.5ex]
\parbox{\linewidth}{\footnotesize\raggedright\textit{Notes.} A parse failure is a post-communication vote that did not map to any option. That agent counts as incorrect for the cell, which is also what defeats the unanimous variant, and the cell itself is retained: all 325 cells are present for every model. Failures are rare everywhere, so the mode comparisons are not driven by adapter behaviour. Wall-clock is the wall time of the complete cell (four agents, two rounds, every agent call), not per call; qwen3.8-flash is both the fastest and the weakest, consistent with the individual-reasoning-floor reading of \S{}4.3. The empty-vote capture noted in the Appendix~A artifact inventory is a separate ledger (released with the package) and is not pooled with this table.}
\end{center}
\end{table}

\FloatBarrier